\documentclass[12pt,a4paper]{article}
\usepackage{jheppub} \usepackage{epsfig}
\def\ee{$e^+e^-$}
\def\Emax{$E_{cm}\leq$}
\def\rd{{\rm d}}
\def\pd{\partial}

\def\as{\alpha_{\rm s}}
\def\beq{\begin{equation}}
\def\eeq{\end{equation}}

\title{Parton Shower Event Generator Development
    1980-2000\footnote{Presentation at
    the 4th International Symposium on the History of Particle
    Physics, CERN, November 2025.}}

\author{Bryan R.\ Webber}
\emailAdd{webber@hep.phy.cam.ac.uk}
\affiliation{Cavendish Laboratory, University of Cambridge,\\
  JJ Thomson Avenue, Cambridge CB3 0US, UK}
\abstract{By the end of the 1970s, QCD was established as the theory
  of the strong interaction.  However, comparisons with experimental
  data were at the level of leading- or next-to-leading-order  perturbation
  theory, which could not account for the properties of the hadronic
  jets that result from energetic parton (quark or gluon)
  production. For many theoretical and practical reasons, there was a
  need for an approach that, while formally less precise, could
  describe jet properties down to the level of individual hadrons.
  Key developments in the 1980s and 90s, described here, were the formulation
  and refinement of the parton shower approximation to all-orders QCD,
  and hadronization models for the parton-to-hadron transition.
  Modelling of the underlying event in hadron collisions also
  became essential. Simulation programs embodying all these features
  are {\em parton shower event generators}, which continue to play a central
  r\^ole in collider physics.}

\begin{document}
\maketitle 

\section{Prologue}
Although the object is to cover the period 1980-2000, it is helpful to
consider briefly the situation of jet studies in the late 1970s.  By
then, jet production had been seen in lepton-hadron and
hadron-hadron collisions and in \ee\ annihilation, where the observation of
2-jet and 3-jet final states provided convincing evidence of
$q\bar q$ and $q\bar qg$ production, respectively.  This and a wide
range of other evidence had by then established QCD as the correct
theory of the strong interaction. However, QCD was only being used to
calculate the jet production processes in the first one or two orders
of perturbation theory.

One of the first presentations~\cite{Soding:1979dr} of
3-jet events was shown at the previous  Symposium~\cite{Wu:1992vc}.
While fixed-order calculations could successfully predict the
distribution of the jet axes in such events, their detailed structure
was more complex than one could ever hope to
compute precisely to any feasible order of perturbative QCD.  Each jet
consists of many charged tracks (mostly $\pi^\pm$) plus a comparable
number of neutrals (mostly photons from $\pi^0\to \gamma\gamma$ decay)
only evident from their deposition of energy in the
calorimetric detector components.

With more and more high-energy colliders coming into operation in the
late 1970s and early 80s,\footnote {PETRA at DESY (1978-86), \ee\ with
  \Emax\  38 GeV; PEP at SLAC (1980-90), \ee\ with \Emax\ 29 GeV; SPS
  Collider at CERN (1981-91), $p\bar p$ with \Emax\ 900 GeV; Tevatron
  Collider at Fermilab (1983-2011), $p\bar p$ with \Emax\ 1.8 TeV. }
it was clear that the internal structure of jets, that is, the numbers,
identities and distributions of particles within them, needed to be
estimated somehow in order to:
\begin{itemize}
\item Quantify the expected deviations from QCD predictions about 
  quarks and gluons due to their `fragmentation' into jets of
  hadrons, to test the Standard Model and determine
  its parameters;
\item Assist in particle physics detector design, for
  example, the optimal type, location and energy and spatial
  resolution of detector components;
\item Design data analysis strategies for particle
  physics experiments;
  \item Correct the data for detector resolution and
    selection effects;
\item Test models of new physics and decide when
 beyond-the-Standard-Model (BSM) signals can be considered
 significant.
\end{itemize}
Furthermore, the most useful tool for these purposes would be an
{\em event generator}, that is, a computer program that would use
(pseudo-)random numbers to generate large samples of simulated
collisions with properties similar to those of real collisions.
 
The first efforts in this direction made use of the
pre-QCD `independent fragmentation'
model of Field and Feynman~\cite{Field:1977fa}.  This had a produced
parton (quark or gluon) sequentially fragmenting directly into a meson and a
parton with lower momentum along the jet axis.  The resulting mesons
were given a momentum component transverse to the jet axis with a
gaussian distribution similar to that seen in soft `minimum bias'
hadron collisions, with a mean value of the order of 300-400 MeV/{\it c}.
However, it became increasingly clear that
the energy scales of the jets that could be produced were far
beyond the essentially soft sub-GeV scale of the dynamics of
independent fragmentation.  The gap between these two scales demanded
to be filled by a treatment that, while not exact in a perturbative sense
to any order, could at least embody semi-quantitatively the features
expected from QCD. The basic components of such a treatment were
formulated in 1980-2000.\footnote{For a more detailed
  contemporaneous review, see ref.~\cite{Webber:1986mc}.}

\section{QCD radiation in hard processes}
In electrodynamics, violent acceleration, creation or annihilation of
fast charged particles causes the radiation of photons, primarily
around the directions of their initial and/or final momenta.  In
similar circumstances, coloured partons
radiate gluons.  Since the strong coupling $\as$ is much larger than
the electromagnetic ($\as/\alpha\sim 15$), this radiation is much more
copious than that of photons. Furthermore, the gluons are themselves
coloured, so they emit further gluons, as well as quark-antiquark
pairs. At some later time the resulting  parton showers undergo a
{\em hadronization} process to become the jets of hadrons observed in detectors.

Theoretical advances in formulating this process quantitatively were
initiated by Dokshitzer, Diakonov and Troian~\cite{DDT} (eventually
published in English as~\cite{Dokshitzer:1978hw}) and Konishi,
Ukawa and Veneziano~\cite{Konishi:1979cb}.  The key ingredient was a
sequence of $1\to 2$ parton splittings $q\to qg$, $g\to gg$, $g\to
q\bar q$, $\bar q\to \bar qg$, starting at the energy scale of the jet
production process and degrading the parton energies at each step
until reaching the soft scale at which hadrons would be
formed. However, these authors concentrated on analytical parton-level
results rather than jet simulations.  That step was taken by Fox and
Wolfram~\cite{Fox:1979ag} at Cal Tech and by Odorico and
Mazzanti~\cite{Odorico:1980gg,Mazzanti:1980jj} at Bologna at about the
same time.  Their contribution was to use the Monte Carlo technique,
that is, to use (pseudo-)random numbers to generate values of the dynamical
variables of the parton shower with probability distributions that
mimic those predicted by QCD. The resulting programs were the first
{\em parton shower event generators} (PSEGs).

\section{Parton shower simulation}

\begin{figure}[ht]
  \centering
  \epsfig{width=0.49\textwidth,file=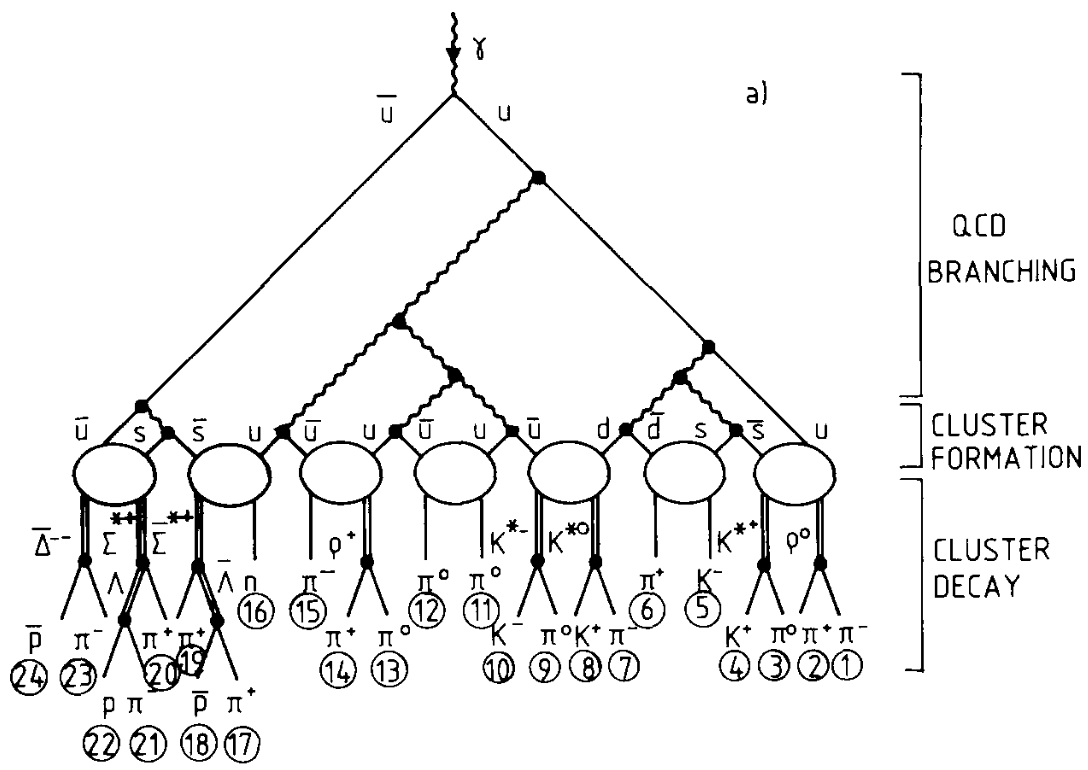}
  \epsfig{width=0.49\textwidth,file=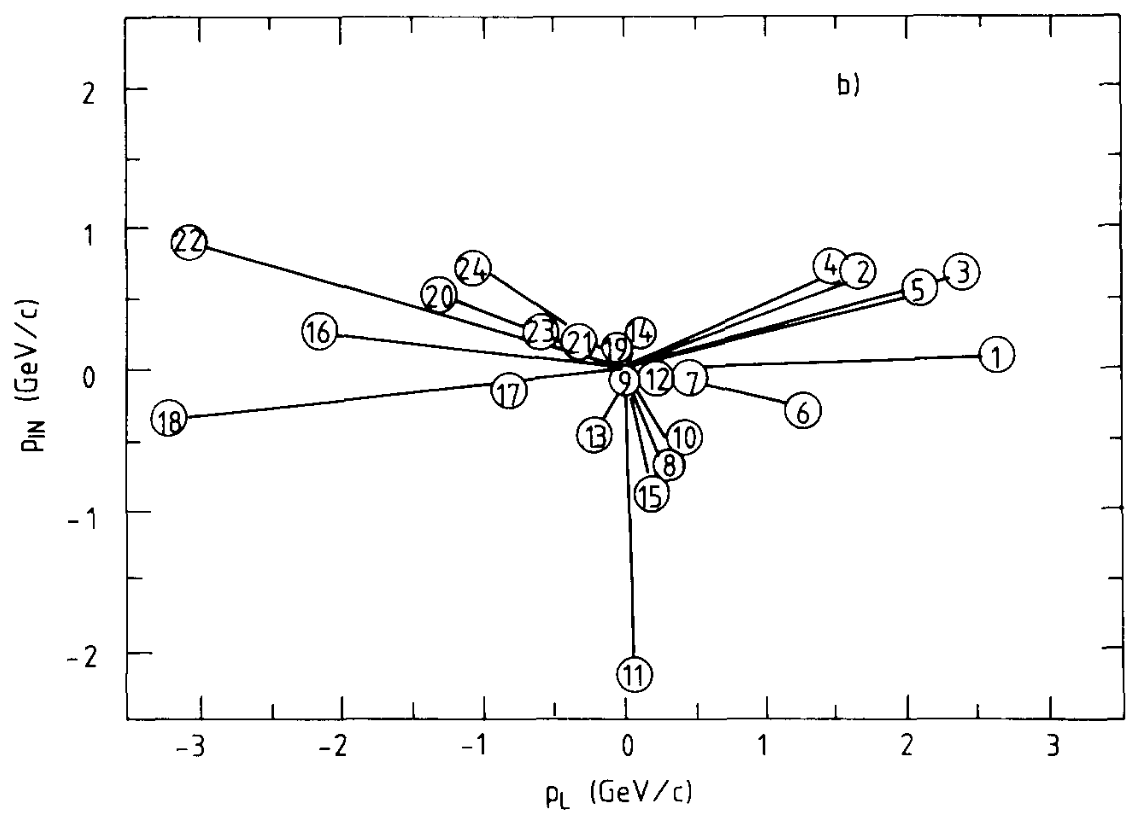}
  \caption{\label{fig:bwevent} An early simulated \ee\ annihilation
    event, from ref.~\cite{Webber:1983if}.}
\end{figure}

Figure~\ref{fig:bwevent} is an example of a simulated  \ee\
annihilation event from an early PSEG, for
comparison with the real events shown in ref.~\cite{Wu:1992vc}.
Part (a) is a schematic depiction of the development of the shower by
sequential parton branching, followed by hadronization according to
the `cluster' model to be discussed below.  Part (b) shows the
resulting hadron momenta, in this case corresponding to a three-jet
configuration due to the emission of a high-energy gluon early in the
shower.

\subsection{Parton branching}
The fundamental step of the parton shower is a branching of parton
type $i\to j+k$ with differential probability
\beq\label{eq:split_dist}
\rd{\cal P}  \simeq \frac{\as}{2\pi} \frac{\rd
  q^2}{q^2}\rd z \frac{\rd\phi}{2\pi} P_{ji}(z,\phi)\,.
\eeq

Here $q^2$ is an {\em evolution variable} to be specified,
$z$ is the fraction of its momentum carried by
parton $j$  (so the other emitted parton $k$ has momentum fraction $1-z$),
 $\phi$ is the azimuthal angle of the splitting with respect to
 the direction of motion of $i$, and $P_{ji}$ is the relevant
 Dokshitzer-Gribov-Lipatov-Altarelli-Parisi (DGLAP) splitting
 function~\cite{Gribov:1972rt,Lipatov:1974qm,Dokshitzer:1977sg,Altarelli:1977zs}.

 The expression (\ref{eq:split_dist}) takes account of the dominant
 contributions from almost-collinear branching, which
 seemed most appropriate for jet evolution.
 The job of a PSEG is then to generate
 a sequence of values of the evolution
 variable and the associated variables $z$ and $\phi$ for each
 branching, from which the kinematics of the shower can be
 constructed.  Among the issues to be addressed are:
 \begin{enumerate}
 \item The energy scale at which the strong coupling is evaluated;
   
 \item The optimal definition and distribution of the evolution variable, and the
   appropriate values at which to initiate and terminate the shower;
   
 \item Likewise for $z$, which could be some combination of the
   fractions of energy and momentum along the
   direction of $i$;
 
 \item The treatment of divergences in the splitting functions at
   $z\to 0$ or 1, due to soft (low-energy) gluon emission, and associated
     virtual corrections;
    
 \item The distribution of the azimuthal angle $\phi$, and its
   correlation with the values at other branchings.

 \end{enumerate}
 
In the earliest parton shower implementations, it was taken for
granted that the evolution variable $q^2$ should be the virtual mass-squared 
of the parent parton $i$.  This was justified by the fact that (for a
massless parton) there is a propagator factor $1/q^2$ in the Feynman
graph that is being approximated.  The same quantity was used for the
argument of the strong coupling, $\as(q^2)$.  For the momentum
fraction $z$, a common choice was the fraction of the combination
$E+p_L$, where $p_L$ is the momentum component along the direction of
the parent.  Then at least $z$ is invariant under Lorentz
transformations along that direction.  A simple calculation then shows
that in the splitting $i\to j+k$ the transverse momenta of $j$ an $k$
are given by
\beq\label{eq:split_pt}
p_T^2 = z(1-z)q_i^2 -(1-z)q_j^2 - zq_k^2\,.
\eeq
This means that, once a value of the parent virtual mass $q_i$ has been
chosen, the momentum fraction $z$ and the virtual masses of the offspring
$q_{j,k}$ are constrained to lie in a kinematic region that yields a real value of
$p_T$.  Clearly, $q_{j,k}<q_i$, so the shower evolves to lower and
lower values of $q$, and $\as(q^2)$ grows larger until the process of
hadron formation sets in.  In practice, a fixed cutoff $q>Q_0$ is
imposed and a hadronization model takes over at that point.  Then
eq.(\ref{eq:split_pt}) implies the kinematic constraint
$z(1-z)>Q_0^2/q_i^2$, which defines an allowed region
$z_l(q_i) < z <z_u(q_i)$, where $z_l(q)\simeq Q_0^2/q^2\simeq
1-z_u(q)$ for $q\gg Q_0$.  A value of $z$ was chosen within this region,
distributed according to the relevant splitting function.  The
divergences of those splitting functions with singularities at $z=0$
or 1 were thus avoided because of the cutoff.  Any azimuthal angular
dependence of the splitting was neglected, $\phi$ being chosen at
random.

The distribution of the evolution variable in a parton shower is
governed by the {\em Sudakov form factor}, by extension of earlier
work on QED~\cite{Sudakov:1954sw}.  This factor $\Delta_i(Q,q)$
represents the probability of a parton of type $i$ {\it not splitting}
in a range of the evolution variable between $Q$ and $q<Q$.  Using
eq.(\ref{eq:split_dist}), it must satisfy
\beq
\frac{\pd\Delta_i}{\pd q} = \Delta_i(Q,q)\frac{\as(q)}{\pi} \frac 1q
\sum_j\int_{z_l(q)}^{z_u(q)}\rd z\int\frac{\rd\phi}{2\pi}
P_{ji}(z,\phi)\,,
\eeq
so
\beq\label{eq:sud_fac}
\Delta_i(Q,q) = \exp\left(-\int_q^Q\frac{\rd q'}{q'}\frac{\as(q')}{\pi}
\sum_j\int_{z_l(q')}^{z_u(q')}\rd z \int\frac{\rd\phi}{2\pi}
P_{ji}(z,\phi)\right)\,.
\eeq
Going back to the splitting $i\to j+k$, the virtual mass of $j$ could
then be chosen by comparing $\Delta_j(q_i,q_j)$ to a random
numbers $R_j\in [0,1]$.  If  $R_j< \Delta_j(q_i,Q_0)$ then parton $j$
cannot branch and its virtual mass is set to $Q_0$.  Otherwise, it is obtained
by solving  $\Delta_j(q_i,q_j)=R_j$.  Similarly for parton $k$.  If
the chosen set of $(z,q_j,q_k)$ lay outside the kinematically
allowed region, then another set was selected.

\begin{figure}[ht]
  \centering
  \epsfig{width=0.5\textwidth,file=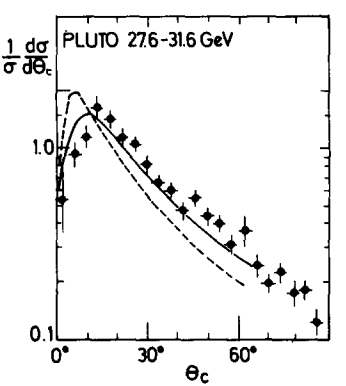}
  \caption{\label{fig:KP_plot}Opposite-side angular correlation
    between charged hadrons. The angular separation of contributing
    pairs is $180^o-\theta_c$.  Solid: with parton shower. Dashed: no
    parton shower. In both cases hadronization is included. From
    ref.~\cite{Kajantie:1980we}.}
\end{figure}

The earliest example (that I can find) of comparison of a Monte Carlo
parton shower like this with experimental data is that of Kajantie and
Pietarinen in 1980.  Figure~\ref{fig:KP_plot} shows a comparison of
their results with data of
  the PLUTO collaboration at PETRA on two-particle angular
  correlations~\cite{PLUTO:1979vfu}.  As in fig.~\ref{fig:bwevent},
  a cluster hadronization model, to be discussed later, was used.
  
A number of improvements to this basic picture were developed rapidly
over the early 1980s. Concerning the argument of the running coupling, as
in QED this should be set by the maximum virtual mass of the emitted
boson whenever a soft (low-momentum) gauge boson is
emitted~\cite{Gribov:1972ri}.  From eq.(\ref{eq:split_pt}) we see that
$q_j^2<zq_i^2$ and $q_k^2<(1-z)q_i^2$.  When $j$ is soft, $z$ is
small, and when $k$ is
soft, $1-z$ is small. Therefore we can cover both possibilities, that
$j$ or $k$ is a soft gluon,  by using $z(1-z)q^2$ as the argument of
$\as$.

The most important development was the introduction of {\em coherent
  branching}, either through angular-ordered evolution or a dipole
formulation of the parton shower.

\subsection{Angular ordering}
The representation of a jet by an essentially classical probabilistic
process of multiple parton emission looks surprising in the
context of quantum field theory.  What happened to the interference
between different contributing amplitudes?  The answer lies in the
assumption that only almost-collinear (small $q^2$) splittings are
important. It is difficult for an emitted parton to be almost-collinear with
two different emitters, so interference between different emission
amplitudes is suppressed.  The sequence of almost-collinear  emissions
with ordered $q^2$ leads to a single-logarithmic scaling violation in
the overall momentum distribution of partons in the jet.  But some
quantities have double-logarithmic scaling violations, because there
are also enhanced amplitudes for soft ($z\to 0$ or 1) gluon emissions.
Indeed, the Sudakov factor (\ref{eq:sud_fac}) has this feature.
Observable jet properties sensitive to soft gluon emission include
the average number of particles in a jet, and their distribution at
small fractions of the overall jet momentum.  Since a soft gluon can
be emitted coherently by two different emitters, it seemed for a while
that such properties could never be simulated by a classical PSEG.

A crucial development in the early 1980s was the
discovery~\cite{Mueller:1981ex,Ermolaev:1981cm} that an
{\it angular ordered} parton shower could simulate the effects of
coherent soft gluon emission for a wide range of jet observables.
Consider the coherent emission of a soft gluon $g$ from the two final
partons in the splitting $i\to j+k$ with opening angle $\theta_{jk}$.  It turns
out that, averaged over the azimuthal angle, emission from $j$ at angles
$\theta_ {jg}<\theta_{jk}$ and from $k$ with $\theta_
{kg}<\theta_{jk}$ can be treated as incoherent.  Outside these two
cones, the emission  can be regarded as coming from the parent parton $i$ with
$\theta_{ig}>\theta_{jk}$, and so it can be generated in an angular-ordered branching
$i\to i+g$ {\em before} $i\to j+k$.

Since each parton in the shower can now only branch into a restricted
angular region, the number of branchings, and hence of particles in
the jet, increases more slowly with energy than it would in the absence of
angular ordering.  As illustrated in the Appendix, the resulting
average multiplicity of charged particles in \ee\ annihilation is in
good agreement with experiment.

\subsection{Dipole shower}
An alternative implementation of parton showers is the {\em dipole
  formulation}~\cite{Gustafson:1987rq}, introduced in the late
  1980's.  As the name implies, this treats the shower as a sequence
  of splittings of colour-anticolour dipoles rather than individual
  partons.  A dipole splits by radiating a gluon with the characteristic
  dipole distribution in its rest frame, which translates to
  collimated emission in the jet frame. Instead of ordering in angle,
  the splittings are ordered in transverse momentum $k_t$ with respect to
  the dipole axis in its rest frame.
  
\begin{figure}[ht]
  \centering
  \epsfig{width=0.9\textwidth,file=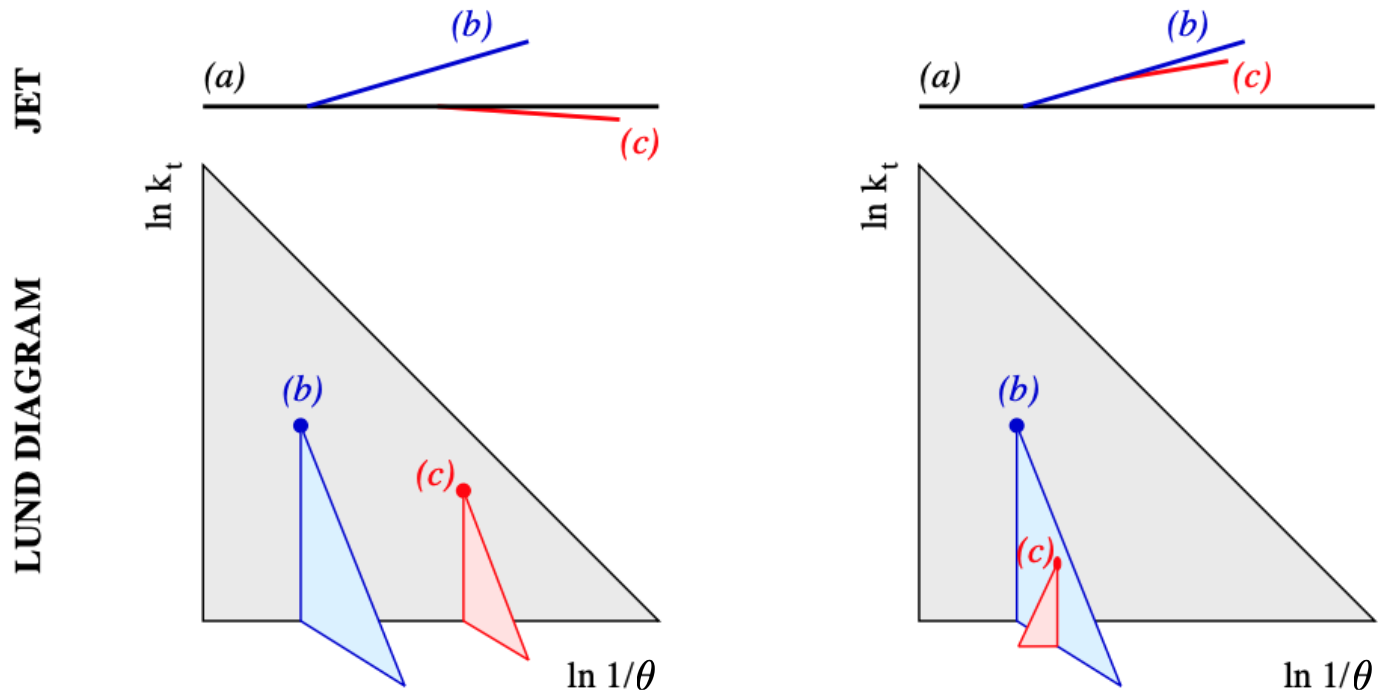}
  \caption{\label{fig:lund} Parton-shower and Lund-diagram
    representations of jets.  Adapted  from ref.\cite{Dreyer:2018nbf}.}
\end{figure}

  The angular-ordered parton shower and $k_t$-ordered dipole shower
  can be seen to be equivalent by viewing them in the {\em Lund
    diagram}~\cite{Andersson:1988gp}.  Figure~\ref{fig:lund}
    shows examples of this.  Here
    $\theta$ is the angle of an emission and $k_t$ is its relative
    transverse momentum.  The kinematic constraint $k_t<Q\theta$, where $Q$ is
    the jet energy scale, defines the region shown in grey.  Every
    branching adds a region for further emission, depicted by the
    coloured ``fins''.  The angular-ordered approach evolves the
    shower by moving horizontally from left (large angles) to right,
    while the  $k_t$-ordered shower moves from top (large $k_t$) to
    bottom.

    The fact that the same shower can be generated in
    different ways emphasises that the sequence of classical
    splittings is not a literal representation of the quantum
    process of jet formation. Only the observable final state has
    physical significance.

\subsection{Azimuthal correlations}
An important conceptual development was the treatment of
azimuthal correlations in the shower,
using a method proposed by Collins~\cite{Collins:1987cp}
and implemented by Knowles~\cite{Knowles:1988vs,Knowles:1988hu}.
Such correlations are a pure quantum effect and were initially
regarded as impossible to reproduce in a classical simulation.  The
solution lay in the fact that information can be propagated backwards
as well as forwards through the shower to simulate acausal quantum
correlations. One first generates the
complete event with all kinematics reconstructed, except for the azimuthal
angles of the branchings.  Then one angle is chosen at random and the
others are generated using information on its value, transmitted
backwards and forwards to all branches via density matrices.

\section{Hadronization models}
\begin{figure}[ht]
  \centering
 \epsfig{width=0.45\textwidth,file=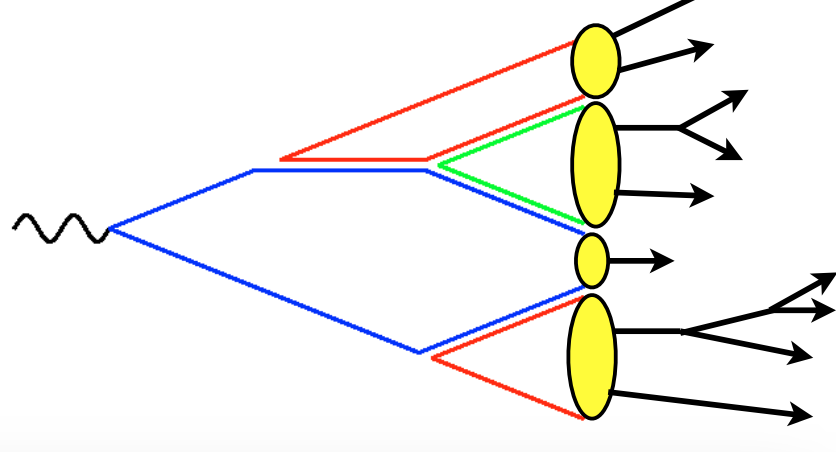}
  \epsfig{width=0.45\textwidth,file=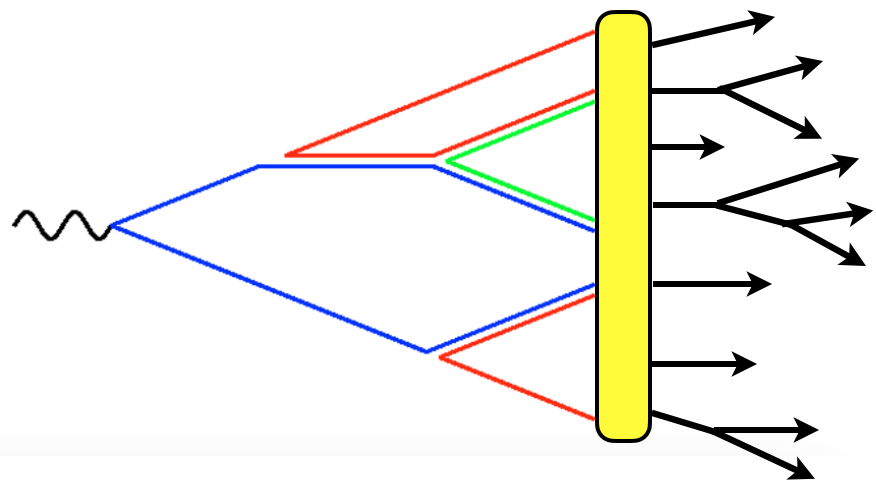}
 \caption{\label{fig:models} Cluster and string hadronization.}
\end{figure}

The parton shower is terminated when it reaches the bottom
of the Lund diagram, defined by a minimum resolvable transverse
momentum of emission. At this point the partons are converted into the
hadrons observed in experiments.  This process still cannot be
understood from first principles and has to be modelled.  The
hadronization models developed in the 1980s remain pretty much
unchanged to the present day.  They rely on two generally accepted
principles:
\begin{enumerate}
  \item Universality: hadronization should not depend on the nature or scale of
    the process that initiated the shower;
  \item Locality: it should only redistribute the colour, flavour and
    momentum of partons over limited regions of phase space.
  \end{enumerate}
  This has led to two successful models: cluster and string
  hadronization, depicted in fig.~\ref{fig:models}.
  
\subsection{Cluster model}
The cluster
model~\cite{Wolfram:1980gg,Field:1982dg,Webber:1983if}, is based
  on the {\em preconfinement} property of the
parton shower~\cite{Amati:1979fg}, namely that the structure
of the shower is such that colour-neutral colour-anticolour
pairs are formed with a mass spectrum that, at a shower cutoff scale
$Q_0$ much lower than the initial jet energy scale, becomes
independent of that scale and the nature of the jet.
These preconfined pairs are used to form low-mass clusters,
as shown in the left-hand panel of fig.~\ref{fig:models}.
Gluons at the end of the
shower are assumed to split spontaneously into quark-antiquark pairs,
which combine with their colour partners to form the
clusters. For a low value of the shower cutoff ($Q_0=0.6$ GeV in
fig.~\ref{fig:bwevent}) the clusters can be assumed to decay directly
to pairs of stable and unstable hadrons via a simple statistical
model.\footnote{The earlier simulation shown in fig.~\ref{fig:KP_plot}
  used a cluster hadronization model with a higher cutoff on the showers,
 $Q_0=2$ GeV, and the clusters were fragmented using the Field-Feynman
 model.}
  \subsection{String model}
Briefly, the string model~\cite{Artru:1974hr,Andersson:1983jt} is
based on the idea that the gluonic QCD field of
separating colour charges eventually collapses into a stringlike
configuration due to its self-interaction.  The string then
disintegrates into hadrons by spontaneous production of
quark-antiquark pairs in its intense colour
field~\cite{Andersson:1983ia}, as shown in the right-hand panel of
fig.~\ref{fig:models}.
The main difference from the cluster model is that gluons at the end
of the shower are not split, but are manifest instead as kinks in the
configuration of the string.

\section{Hadron collisions}
\subsection{Initial-state showers}
In the case of \ee\ annihilation into hadrons, there are no
strongly-interacting particles in the initial state, so all parton
showering takes place in the development of the outgoing jets.  The
partons initiating the jets have large timelike ($E^2>p^2$) virtual
masses, which evolve downwards to the hadronization scale.  However,
with the growing number and importance of hadron colliders, especially
following the discovery of the electroweak $W^\pm$ and $Z^0$ bosons at
the CERN $p\bar p$ collider in 1983, it became essential to simulate also the
showering from initial-state partons.  Here the dynamics seemed quite
different: one starts with incoming hadrons consisting of partons with
low virtual masses, which become more and more spacelike ($E^2<p^2$)
as they radiate timelike partons that themselves initiate showers.
Eventually, highly spacelike partons from the two colliding hadrons
meet and undergo hard scattering, as in jet production, or
annihilate each other, as in electroweak boson production.

To simulate initial-state showering in this `forward evolution'
sequence seemed natural but posed formidable technical challenges.
While one could choose the momenta of the partons in the incoming
hadrons with the distributions known from deep inelastic lepton
scattering, there was no control over the momenta (or even
identities) of the spacelike partons generated by showering. In
particular, for example, to make a $Z^0$ boson one needs a quark from
one hadron and an antiquark of the same species from the other, with
just the right combined momentum and energy to form the boson.
The probability of that outcome from two random showering processes is
very small, making for an impossibly inefficient simulation.

After various attempts to overcome this
problem~\cite{Odorico:1982cu,Field:1982vz,Odorico:1983yf,Shatz:1984fb},
it appeared that a better option would be to generate initial-state
parton showers by {\em backward evolution}. For example, one starts with
a quark-antiquark pair with the correct momenta to form a $Z^0$, then
generates a sequence of branchings until their spacelike virtual
masses are low enough for them to fit into their respective incoming
hadrons.  However, the
problem is still not completely solved: naively applying
eq.(\ref{eq:split_dist}) to generate a backward splitting, $j\to i$
with emission of $k$, does not ensure that  $i$ will have a momentum
distribution consistent with that of such a parton in the relevant
hadron.  Indeed, its momentum may be greater than that of the hadron,
leading to rejection of the simulated event. So again one would have
an unacceptably low efficiency.

A complete solution was found by Sj\"ostrand~\cite{Sjostrand:1985xi} in
1985. Roughly speaking, the backward evolution of the spacelike
partons is `guided' by the parton distribution
functions (PDFs) of the incoming hadrons. The Sudakov form factor for
choosing the scale of the next branching of a parton with momentum
fraction $x$ is modified to take account of the scale dependence of
the PDFs at that value of $x$, and the modification is compensated by
reweighting the splitting function $P_{ji}(z)$ in
eq.(\ref{eq:split_dist}) by the appropriate ratio of PDFs in choosing
the momentum fraction $x'=x/z$ for the parent parton $i$.  In
this way the parent parton is guided into a region of $x'$ where its
PDF is largest. In particular $z<x$ can never be chosen because the
PDFs are zero for $x'>1$.

An important feature of initial-state showers is that they generate
momentum in directions transverse to that of the incoming hadrons.
In electroweak boson production, for example, the transverse momentum
($p_t$), of the boson will be the vector sum of those of the spacelike
partons that collide to create it.  When combined with a small `intrinsic' $p_t$
associated with the low-scale wavefunctions of the incoming hadrons,
this gives a good account of the $p_t$ distribution of the produced
boson, as shown in the Appendix.

\subsection{Underlying event}
Most of the events at hadron colliders do not involve any hard
scattering: they are so-called {\em minimum-bias} (ideally no-bias)
collisions, in which multiple hadrons are emitted with limited
transverse momenta.

In hard-scattering events, in addition to the radiation from initial-
and final-state partons participating in the hard subprocess, there is
soft hadron production, which was initially expected to look much like
that in minimum-bias events.  However, it became clear from
hard-scattering data from the CERN and Fermilab $p\bar p$ colliders
that the underlying event is correlated with the hard subprocess.  The
protons are extended objects with a radius of the order of 1 fm, and
the probability of a hard primary parton-parton interaction increases the more their
transverse positions overlap.  But then the probability of
not-so-hard  secondary interactions between the spectator partons also
increases.  Thus the overall underlying activity increases with the
hardness of the primary subprocess.  This led to the simulation of the
underlying event by multiple parton interaction
models~\cite{Sjostrand:1987su,Butterworth:1996zw,Borozan:2002fk},
which, as shown in the Appendix, can reproduce the underlying
event activity seen in the data.

\section{Parton shower event generator programs}
To qualify as a PSEG, a program must generate complete simulated 
  events in three stages: 
  \begin{enumerate}
    \item A hard subprocess, e.g. \ee$\to q\bar q$,  $eq\to eq$,
      $qg\to qg$ or $q\bar q\to Z^0$;
    \item Parton showers from all incoming and/or outgoing partons; 
    \item Hadronization. 
    \end{enumerate}

Early programs fulfilling those criteria were
COJETS~\cite{Odorico:1983yf},
ISAJET~\cite{Paige:1982wv,Paige:1986vk} and
FIELDAJET~\cite{Field:1985tg}.  All of these used the Field-Feynman
independent fragmentation model of hadronization and did not include
QCD coherence effects in their parton showers.  This led to their
diminishing use in the longer term, in comparison with the ancestors
of the present-day workhorse PSEGs: PYTHIA, HERWIG and SHERPA.

\subsection{JETSET and PYTHIA}
JETSET was the Lund Monte Carlo for \ee\ annihilation.  Early
versions~\cite{Sjostrand:1982fn,Sjostrand:1982am} were concerned only
with what we would nowadays call hadronization, using the Lund string
model~\cite{Andersson:1983ia} interfaced directly to fixed-order
($q\bar q$, $q\bar q g$, ...) partonic final states.  It was not until
version 6~\cite{Sjostrand:1985ys,Sjostrand:1986hx} that parton showers
were included, with options to use the formulation of
ref.~\cite{Kajantie:1980we} or \cite{Marchesini:1983bm}.

By the mid-1980s, with the successes of the $p\bar p$ colliders at CERN
and Fermilab, and the HERA $e^\pm p$ collider under construction at DESY,
it became essential for event generators to simulate collisions of
hadrons. The 1985 breakthough for the efficient generation of
initial-state parton showers~\cite{Sjostrand:1985xi} led to
PYTHIA~\cite{Bengtsson:1987kr}, the extension of JETSET to
hadron-hadron and lepton-hadron collisions.\footnote{For a detailed
  history of PYTHIA, see~\cite{Sjostrand:2019zhc}.}

\subsection{ARIADNE}
ARIADNE~\cite{Lonnblad:1992tz} used the dipole formulation of parton
showers, discussed above, together with the JETSET string model for
hadronization.  The program was developed primarily to simulate hadron
production in \ee\ annihilation, where it gave a very good description of the
data, as illustrated in the Appendix, but it has given way to PYTHIA
for processes with initial-state hadrons.

\subsection{EARWIG and HERWIG}
Here I can give more details, as I was personally involved.
I was at CERN during 1982-83, where I first met Pino Marchesini and we began our
long collaboration on the Monte Carlo event generator that became
HERWIG, as well as on many other topics in QCD.  Pino had been working
on soft gluon coherence effects~\cite{Bassetto:1982ma,Bassetto:1983mvz}
and, as outlined above, these could be simulated by angular-ordering the
parton shower, so we decided to write a Monte Carlo
program including this feature~\cite{Marchesini:1983bm}.
At that stage it was just a gluon shower, which we compared with various analytical
predictions.  By adding quarks to the angular-ordered shower, it could be
matched to a cluster hadronization model and compared with
\ee\ data~\cite{Webber:1983if}.  That program was informally
called EARWIG, for `Electron Annihilation Reactions With Interfering
Gluons'.

Further comparisons with new data on coherence effects in \ee$\to 3$
jets~\cite{Petersen:1984tc} and hadron multiplicities in
jets~\cite{UA2:1984tht} were sufficiently promising that we decided to
rewrite the code in a more modular form and use it as the basis for a
complete event generator for QCD processes in all types of
collisions. The resulting program was
called HERWIG~\cite{Marchesini:1987cf}, for `Hadron Emission Reactions
With Interfering Gluons', also as a humorous tribute to Herwig
Schopper, then Director General of CERN.

\begin{figure}[ht]
  \begin{center}
  \epsfig{width=0.49\textwidth,file=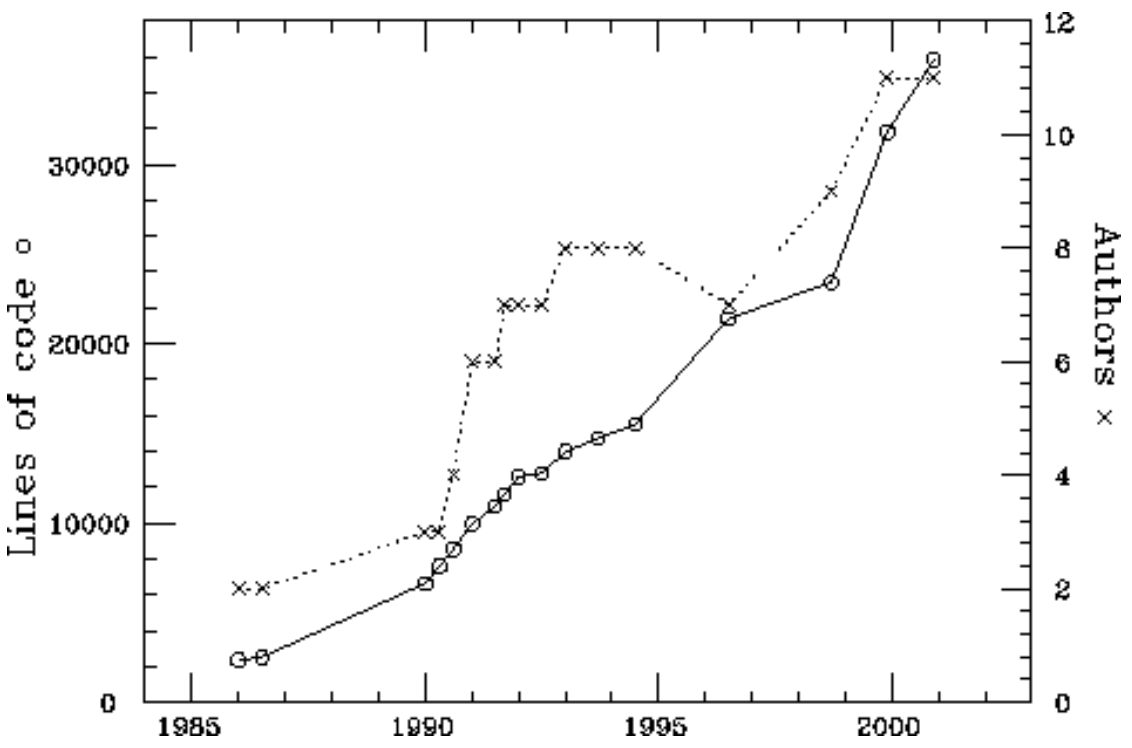}
  \epsfig{width=0.49\textwidth,file=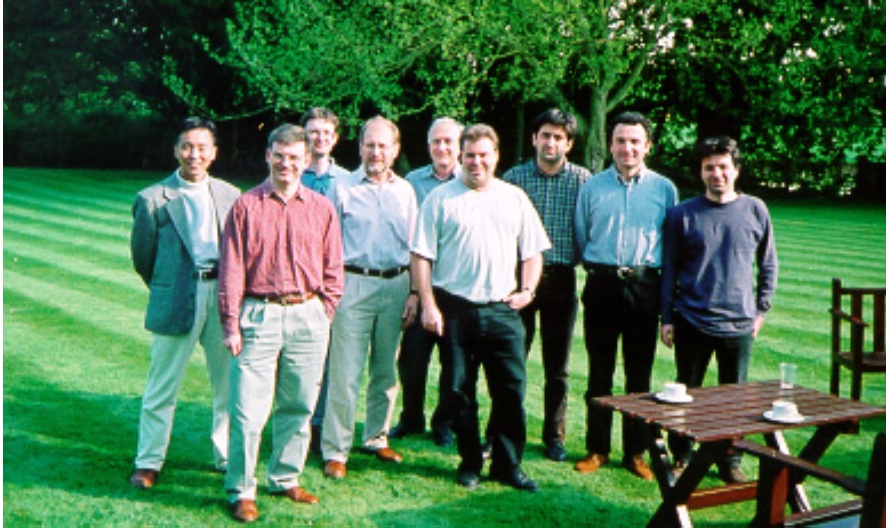}
  \caption{\label{fig:HWcollab}Left: size of the HERWIG program, and
    number of authors, up to 2001. Right: HERWIG authors in 2001.}
\end{center}
\end {figure}

Theoretical development of the program continued,
including for example soft gluon coherence in heavy quark
processes~\cite{Marchesini:1989yk}
and, with Stefano Catani,  the so-called CMW
scheme~\cite{Catani:1990rr} for improving precision at high $x$.
By 1992 we had assembled a small collaboration and produced
HERWIG version 5~\cite{Marchesini:1991ch}.
The size of the program, and of the collaboration, grew rapidly over
the next few years, as illustrated in fig.~\ref{fig:HWcollab},
culminating in 2000 with version 6~\cite{Corcella:2000bw}.

The Fortran code was becoming difficult to manage,
and Fortran was falling out of favour with the particle physics community,
so in 2001 a meeting of authors was convened, shown in
fig.~\ref{fig:HWcollab}, where it was decided to rewrite the program
in the object-oriented language C++, leading to
Herwig++~\cite{Gieseke:2003hm}, which with many further refinements
would eventually become HERWIG version 7~\cite{Bellm:2015jjp}.

\subsection{APACIC++ and SHERPA}
The use of C++ for development of a parton shower generator had in
fact already started with the introduction in 1999 of APACIC++, `A
PArton Cascade in C++' by Frank Krauss and
collaborators~\cite{Krauss:1999fc,Kuhn:2000dk}.  This was a generator
for \ee\ annihilation into hadron jets, which had to be interfaced to
the PYTHIA string model for hadron production.  Later it would be
absorbed into the fully-fledged event generator
SHERPA~\cite{Gleisberg:2003xi}, with its own matrix-element generator
for hard subprocesses and cluster model for hadronization, as well as
initial-state showering and underlying event modelling for
hadron-hadron collisions~\cite{Gleisberg:2008ta}.

\section{Epilogue}
 PYTHIA, HERWIG and SHERPA continue to be developed and widely used
  (by both theorists and experimentalist), with ongoing improvements
  to:
  \begin{itemize}
    \item Matching of parton showers to hard subprocess (NLO, some
      NNLO)
    \item Precision of parton showers (aiming for NLO)
      \item Underlying event (colour structure, double parton
        scattering,\ldots)
      \item Hadronization models (not so much\ldots)
      \end{itemize}

The existence of the three completely independent all-purpose event
generators has proved valuable in giving
some indication of the uncertainties involved in modelling the
complex processes of interest at high-energy colliders.  It has also
injected a valuable element of competition into the quest for more and
more precise simulation of such processes.

\appendix
\section{Illustrative results}
\begin{figure}[htb]
  \begin{center}
      \epsfig{width=0.7\textwidth,file=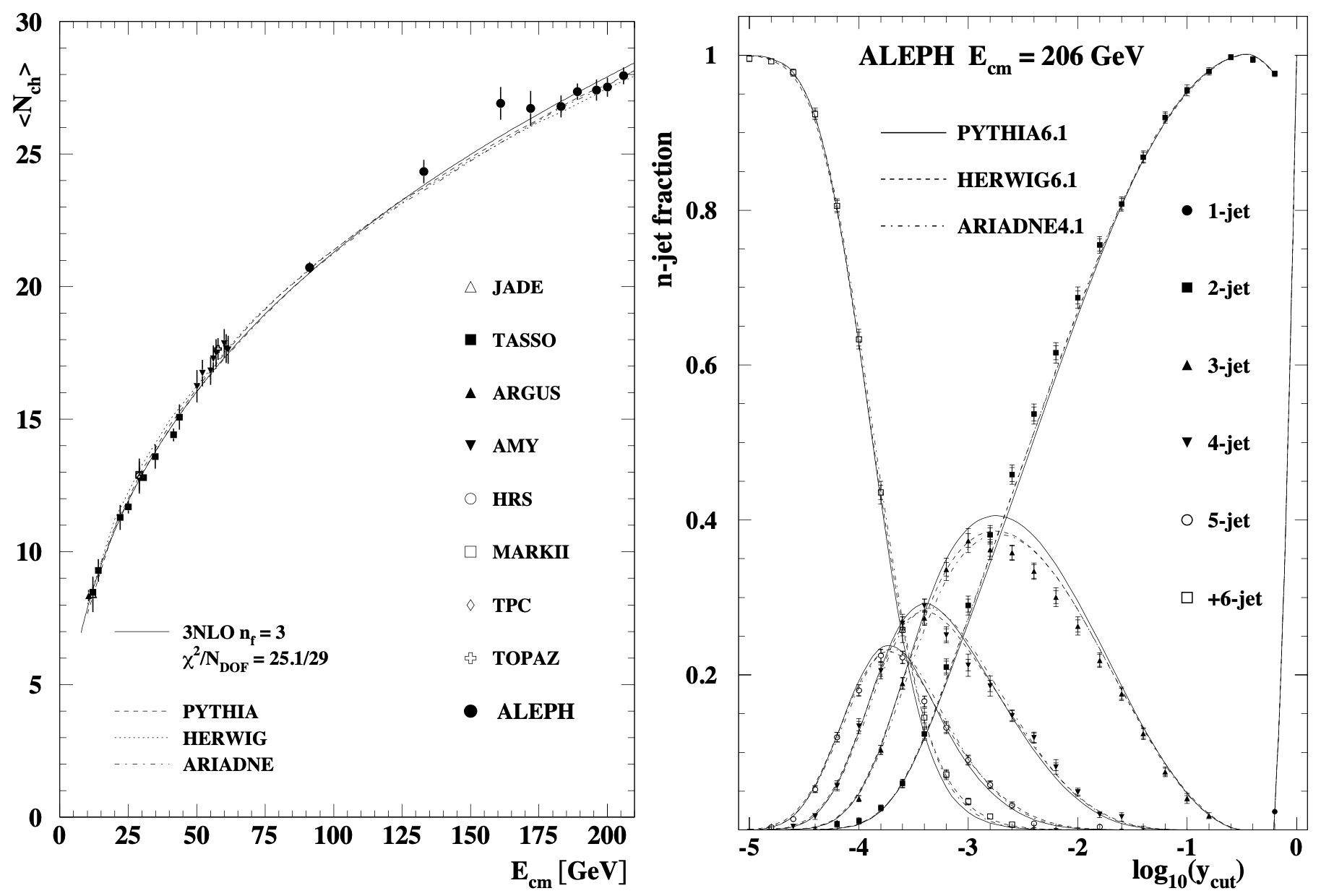}
   \end{center}
   \caption{\label{fig:ee}Comparisons with \ee\ data.
  Left: charged hadron multiplicity {\it vs} centre-of-mass energy. Right: jet
  fractions {\it vs} jet resolution.  Figure from ref.~\cite{ALEPH:2003obs}.}
\end{figure}

\begin{figure}[htb]
  \begin{center}
     \epsfig{width=0.49\textwidth,file=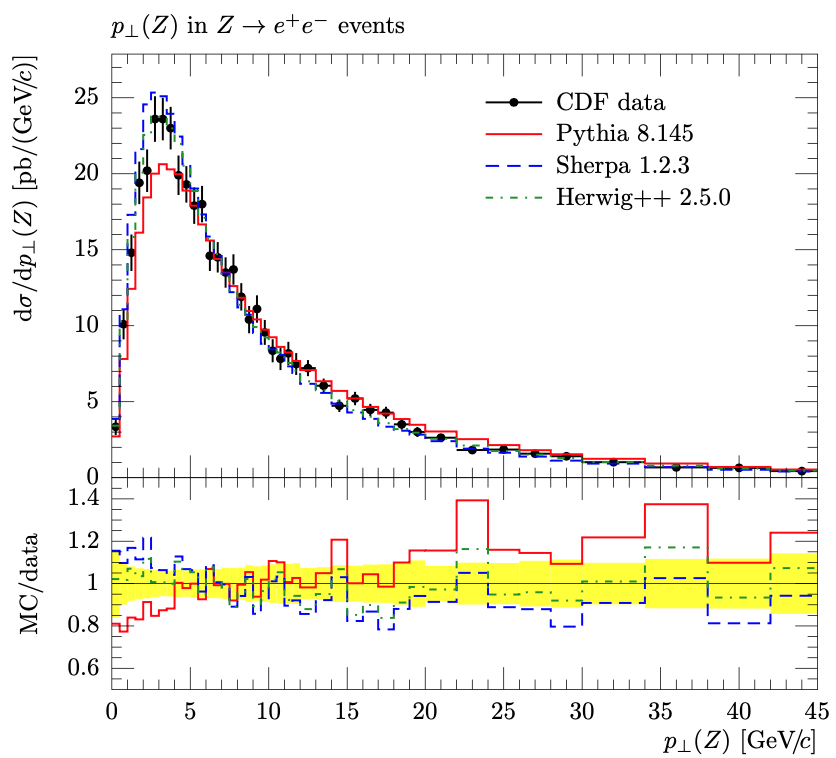}
     \epsfig{width=0.49\textwidth,file=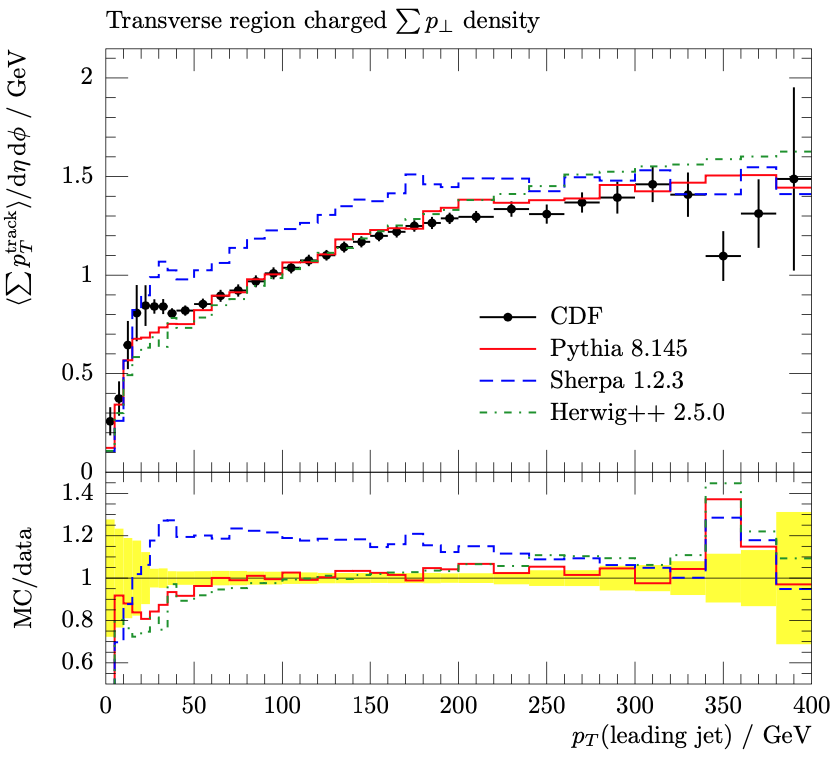}
\end{center}
\caption{\label{fig:ppInit}
  Left: transverse moment of $Z^0$ due to
  initial-state showers in  $\bar p p\to Z^0$.
  Right: underlying event activity {\it vs} hardest jet transverse momentum in
  $\bar p p\to$ jets. Figure from ref.~\cite{Buckley:2011ms}.}
\end{figure}

\begin{figure}[htb]
  \begin{center}
  \epsfig{width=0.45\textwidth,file=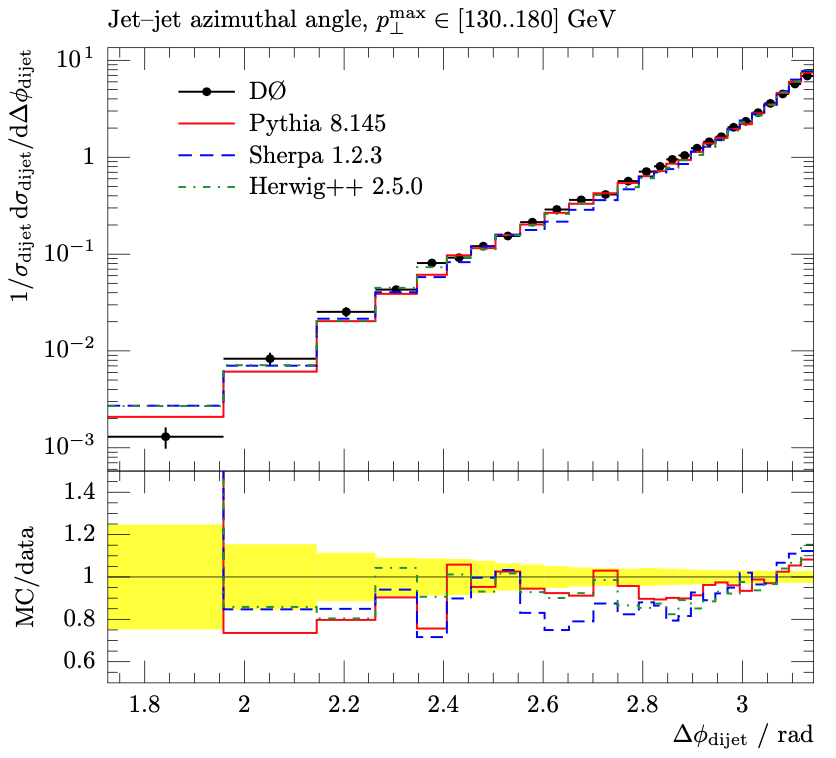}
 \epsfig{width=0.45\textwidth,file=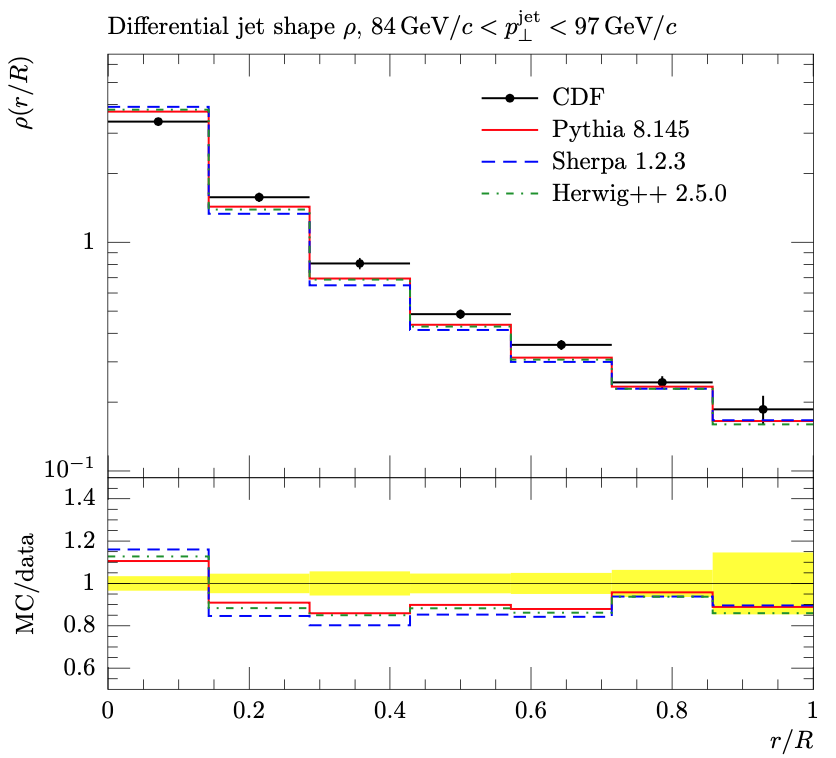}
\end{center}
\caption{\label{fig:ppJets}Jets in $\bar p p$ collisions.
Left: dijet angular correlation. Right: jet shape. Figure from
ref.~\cite{Buckley:2011ms}.}
\end{figure}

Figures~\ref{fig:ee}-\ref{fig:ppJets} show a few comparisons between
collider data and results of the event generators PYTHIA, HERWIG,
ARIADNE and SHERPA.

\newpage
\begin{thebibliography}{10}

\bibitem{Soding:1979dr}
P.~S\"oding.
\newblock {Jet analysis}.
\newblock In {\em {1979 EPS High-Energy Physics Conference}}, volume~1, pages
  271--281, Geneva, Switzerland, 1979. CERN.

\bibitem{Wu:1992vc}
S.~L. Wu.
\newblock {Hadron jets and the discovery of the gluon}.
\newblock {\em Conf. Proc. C}, 920624:600--621, 1992.

\bibitem{Field:1977fa}
R.~D. Field and R.~P. Feynman.
\newblock {A Parametrization of the Properties of Quark Jets}.
\newblock {\em Nucl. Phys. B}, 136:1, 1978, doi:10.1016/0550-3213(78)90015-9.

\bibitem{Webber:1986mc}
B.~R. Webber.
\newblock {Monte Carlo Simulation of Hard Hadronic Processes}.
\newblock {\em Ann. Rev. Nucl. Part. Sci.}, 36:253--286, 1986,
  doi:10.1146/annurev.ns.36.120186.001345.

\bibitem{DDT}
Yu.~L. Dokshitzer, D.~I. Diakonov, and S.~I. Troian.
\newblock {Hard Processes in Quantum Chromodynamics (in Russian)}.
\newblock {\em Proc. 13th Winter School of LNPI, Leningrad}, 1978.

\bibitem{Dokshitzer:1978hw}
Yuri~L. Dokshitzer, Dmitri Diakonov, and S.~I. Troian.
\newblock {Hard Processes in Quantum Chromodynamics}.
\newblock {\em Phys. Rept.}, 58:269--395, 1980,
  doi:10.1016/0370-1573(80)90043-5.

\bibitem{Konishi:1979cb}
K.~Konishi, A.~Ukawa, and G.~Veneziano.
\newblock {Jet Calculus: A Simple Algorithm for Resolving QCD Jets}.
\newblock {\em Nucl. Phys. B}, 157:45--107, 1979,
  doi:10.1016/0550-3213(79)90053-1.

\bibitem{Fox:1979ag}
Geoffrey~C. Fox and Stephen Wolfram.
\newblock {A Model for Parton Showers in QCD}.
\newblock {\em Nucl. Phys. B}, 168:285--295, 1980,
  doi:10.1016/0550-3213(80)90111-X.

\bibitem{Odorico:1980gg}
R.~Odorico.
\newblock {Exclusive Calculations for QCD Jets in a Monte Carlo Approach}.
\newblock {\em Nucl. Phys. B}, 172:157--200, 1980,
  doi:10.1016/0550-3213(80)90165-0.
\newblock [Erratum: Nucl.Phys.B 178, 545--545 (1981)].

\bibitem{Mazzanti:1980jj}
P.~Mazzanti and R.~Odorico.
\newblock {A Monte Carlo Program for {QCD} Event Simulation in $e^+ e^-$
  Annihilation at {LEP} Energies}.
\newblock {\em Z. Phys. C}, 7:61, 1980, doi:10.1007/BF01577322.

\bibitem{Webber:1983if}
B.R. Webber.
\newblock {A QCD Model for Jet Fragmentation Including Soft Gluon
  Interference}.
\newblock {\em Nucl. Phys. B}, 238:492--528, 1984,
  doi:10.1016/0550-3213(84)90333-X.

\bibitem{Gribov:1972rt}
V.~N. Gribov and L.~N. Lipatov.
\newblock {e+ e- pair annihilation and deep inelastic e p scattering in
  perturbation theory}.
\newblock {\em Sov. J. Nucl. Phys.}, 15:675--684, 1972.

\bibitem{Lipatov:1974qm}
L.~N. Lipatov.
\newblock {The parton model and perturbation theory}.
\newblock {\em Yad. Fiz.}, 20:181--198, 1974.

\bibitem{Dokshitzer:1977sg}
Yuri~L. Dokshitzer.
\newblock {Calculation of the Structure Functions for Deep Inelastic Scattering
  and e+ e- Annihilation by Perturbation Theory in Quantum Chromodynamics.}
\newblock {\em Sov. Phys. JETP}, 46:641--653, 1977.

\bibitem{Altarelli:1977zs}
Guido Altarelli and G.~Parisi.
\newblock {Asymptotic Freedom in Parton Language}.
\newblock {\em Nucl. Phys. B}, 126:298--318, 1977,
  doi:10.1016/0550-3213(77)90384-4.

\bibitem{Sudakov:1954sw}
V.~V. Sudakov.
\newblock {Vertex Parts at Very High Energies in Quantum Electrodynamics}.
\newblock {\em Sov. Phys. JETP}, 3,4,5,6:65--71, 1956.

\bibitem{Kajantie:1980we}
K.~Kajantie and E.~Pietarinen.
\newblock {Improved Evolution Equations for {QCD}}.
\newblock {\em Phys. Lett. B}, 93:269--273, 1980,
  doi:10.1016/0370-2693(80)90511-0.

\bibitem{PLUTO:1979vfu}
Christoph Berger et~al.
\newblock {Two Particle Correlations in $e^+ e^-$ Annihilation}.
\newblock {\em Phys. Lett. B}, 90:312, 1980, doi:10.1016/0370-2693(80)90750-9.

\bibitem{Gribov:1972ri}
V.~N. Gribov and L.~N. Lipatov.
\newblock {Deep inelastic e p scattering in perturbation theory}.
\newblock {\em Sov. J. Nucl. Phys.}, 15:438--450, 1972.

\bibitem{Mueller:1981ex}
Alfred~H. Mueller.
\newblock {On the Multiplicity of Hadrons in QCD Jets}.
\newblock {\em Phys. Lett. B}, 104:161--164, 1981,
  doi:10.1016/0370-2693(81)90581-5.

\bibitem{Ermolaev:1981cm}
B.~I. Ermolaev and Victor~S. Fadin.
\newblock {Log - Log Asymptotic Form of Exclusive Cross-Sections in Quantum
  Chromodynamics}.
\newblock {\em JETP Lett.}, 33:269--272, 1981.

\bibitem{Gustafson:1987rq}
Gosta Gustafson and Ulf Pettersson.
\newblock {Dipole Formulation of QCD Cascades}.
\newblock {\em Nucl. Phys. B}, 306:746--758, 1988,
  doi:10.1016/0550-3213(88)90441-5.

\bibitem{Andersson:1988gp}
Bo~Andersson, Gosta Gustafson, Leif Lonnblad, and Ulf Pettersson.
\newblock {Coherence Effects in Deep Inelastic Scattering}.
\newblock {\em Z. Phys. C}, 43:625, 1989, doi:10.1007/BF01550942.

\bibitem{Dreyer:2018nbf}
Fr{\'e}d{\'e}ric~A. Dreyer, Gavin~P. Salam, and Gr{\'e}gory Soyez.
\newblock {The Lund Jet Plane}.
\newblock {\em JHEP}, 12:064, 2018, doi:10.1007/JHEP12(2018)064.

\bibitem{Collins:1987cp}
John~C. Collins.
\newblock {Spin Correlations in Monte Carlo Event Generators}.
\newblock {\em Nucl. Phys. B}, 304:794--804, 1988,
  doi:10.1016/0550-3213(88)90654-2.

\bibitem{Knowles:1988vs}
I.~G. Knowles.
\newblock {Spin Correlations in Parton - Parton Scattering}.
\newblock {\em Nucl. Phys. B}, 310:571--588, 1988,
  doi:10.1016/0550-3213(88)90092-2.

\bibitem{Knowles:1988hu}
I.~G. Knowles.
\newblock {A Linear Algorithm for Calculating Spin Correlations in Hadronic
  Collisions}.
\newblock {\em Comput. Phys. Commun.}, 58:271--284, 1990,
  doi:10.1016/0010-4655(90)90063-7.

\bibitem{Wolfram:1980gg}
Stephen Wolfram.
\newblock {Parton and Hadron Production in $e^+ e^-$ Annihilation}.
\newblock In {\em {15th Rencontres de Moriond: Part I, High-Energy Hadronic
  Interactions}}, pages 549--588, 1980.

\bibitem{Field:1982dg}
Richard~D. Field and Stephen Wolfram.
\newblock {A QCD Model for e+ e- Annihilation}.
\newblock {\em Nucl. Phys. B}, 213:65--84, 1983,
  doi:10.1016/0550-3213(83)90175-X.

\bibitem{Amati:1979fg}
D.~Amati and G.~Veneziano.
\newblock {Preconfinement as a Property of Perturbative QCD}.
\newblock {\em Phys. Lett. B}, 83:87--92, 1979,
  doi:10.1016/0370-2693(79)90896-7.

\bibitem{Artru:1974hr}
X.~Artru and G.~Mennessier.
\newblock {String model and multiproduction}.
\newblock {\em Nucl. Phys. B}, 70:93--115, 1974,
  doi:10.1016/0550-3213(74)90360-5.

\bibitem{Andersson:1983jt}
Bo~Andersson, G.~Gustafson, and B.~Soderberg.
\newblock {A General Model for Jet Fragmentation}.
\newblock {\em Z. Phys. C}, 20:317, 1983, doi:10.1007/BF01407824.

\bibitem{Andersson:1983ia}
Bo~Andersson, G.~Gustafson, G.~Ingelman, and T.~Sj\"ostrand.
\newblock {Parton Fragmentation and String Dynamics}.
\newblock {\em Phys. Rept.}, 97:31--145, 1983,
  doi:10.1016/0370-1573(83)90080-7.

\bibitem{Odorico:1982cu}
R.~Odorico.
\newblock {Simulation of {QCD} in Hard Hadronic Processes Including Gluon
  Radiation Effects}.
\newblock {\em Nucl. Phys. B}, 228:381--408, 1983,
  doi:10.1016/0550-3213(83)90331-0.

\bibitem{Field:1982vz}
R.~D. Field, G.~C. Fox, and R.~L. Kelly.
\newblock {Gluon Bremsstrahlung Effects in Hadron - Hadron Collisions}.
\newblock {\em Phys. Lett. B}, 119:439, 1982, doi:10.1016/0370-2693(82)90708-0.

\bibitem{Odorico:1983yf}
R.~Odorico.
\newblock {Cojets: A Monte Carlo Program Simulating QCD in Hadronic Production
  of Jets and Heavy Flavors with Inclusion of Initial QCD Bremsstrahlung}.
\newblock {\em Comput. Phys. Commun.}, 32:139, 1984,
  doi:10.1016/0010-4655(84)90067-5.

\bibitem{Shatz:1984fb}
Michael~Phillip Shatz.
\newblock {A QCD based model of hadron-hadron scattering}.
\newblock California institute of technology thesis, May 1984.

\bibitem{Sjostrand:1985xi}
Torbj\"orn Sj\"ostrand.
\newblock {A Model for Initial State Parton Showers}.
\newblock {\em Phys. Lett. B}, 157:321--325, 1985,
  doi:10.1016/0370-2693(85)90674-4.

\bibitem{Sjostrand:1987su}
Torbj\"orn Sj\"ostrand and Maria van Zijl.
\newblock {A Multiple Interaction Model for the Event Structure in Hadron
  Collisions}.
\newblock {\em Phys. Rev. D}, 36:2019, 1987, doi:10.1103/PhysRevD.36.2019.

\bibitem{Butterworth:1996zw}
J.~M. Butterworth, Jeffrey~R. Forshaw, and M.~H. Seymour.
\newblock {Multiparton interactions in photoproduction at HERA}.
\newblock {\em Z. Phys. C}, 72:637--646, 1996, doi:10.1007/s002880050286.

\bibitem{Borozan:2002fk}
I.~Borozan and M.~H. Seymour.
\newblock {An Eikonal model for multiparticle production in hadron hadron
  interactions}.
\newblock {\em JHEP}, 09:015, 2002, doi:10.1088/1126-6708/2002/09/015.

\bibitem{Paige:1982wv}
Frank~E. Paige and Serban~D. Protopopescu.
\newblock {Isajet: A Monte Carlo Event Generator for $p p$ and $\bar{p} p$
  Interactions. Version 3}.
\newblock {\em eConf}, C8206282:471--477, 1982.

\bibitem{Paige:1986vk}
Frank~E. Paige and Serban~D. Protopopescu.
\newblock {Isajet 5.20: A Monte Carlo Event Generator for $p p$ and $\bar{p} p$
  Interactions}.
\newblock {\em Conf. Proc. C}, 860115:213, 1986.

\bibitem{Field:1985tg}
R.~D. Field.
\newblock {High-energy Multi-Jets at the {CERN} $\bar{p} p$ Collider and the
  {SSC}}.
\newblock {\em Nucl. Phys. B}, 264:687--720, 1986,
  doi:10.1016/0550-3213(86)90504-3.

\bibitem{Sjostrand:1982fn}
Torbj\"orn Sj\"ostrand.
\newblock {The Lund Monte Carlo for Jet Fragmentation}.
\newblock {\em Comput. Phys. Commun.}, 27:243, 1982,
  doi:10.1016/0010-4655(82)90175-8.

\bibitem{Sjostrand:1982am}
Torbj\"orn Sj\"ostrand.
\newblock {The Lund Monte Carlo for e+ e- Jet Physics}.
\newblock {\em Comput. Phys. Commun.}, 28:229, 1983,
  doi:10.1016/0010-4655(83)90041-3.

\bibitem{Sjostrand:1985ys}
Torbj\"orn Sj\"ostrand.
\newblock {The Lund Monte Carlo for Jet Fragmentation and e+ e- Physics: Jetset
  Version 6.2}.
\newblock {\em Comput. Phys. Commun.}, 39:347--407, 1986,
  doi:10.1016/0010-4655(86)90096-2.

\bibitem{Sjostrand:1986hx}
Torbj\"orn Sj\"ostrand and Mats Bengtsson.
\newblock {The Lund Monte Carlo for Jet Fragmentation and e+ e- Physics. Jetset
  Version 6.3: An Update}.
\newblock {\em Comput. Phys. Commun.}, 43:367, 1987,
  doi:10.1016/0010-4655(87)90054-3.

\bibitem{Marchesini:1983bm}
G.~Marchesini and B.R. Webber.
\newblock {Simulation of QCD Jets Including Soft Gluon Interference}.
\newblock {\em Nucl. Phys. B}, 238:1--29, 1984,
  doi:10.1016/0550-3213(84)90463-2.

\bibitem{Bengtsson:1987kr}
Hans-Uno Bengtsson and Torbj\"orn S\"jostrand.
\newblock {The Lund Monte Carlo for Hadronic Processes: Pythia Version 4.8}.
\newblock {\em Comput. Phys. Commun.}, 46:43, 1987,
  doi:10.1016/0010-4655(87)90036-1.

\bibitem{Sjostrand:2019zhc}
Torbj{\"o}rn Sj{\"o}strand.
\newblock {The PYTHIA Event Generator: Past, Present and Future}.
\newblock {\em Comput. Phys. Commun.}, 246:106910, 2020,
  doi:10.1016/j.cpc.2019.106910.

\bibitem{Lonnblad:1992tz}
Leif Lonnblad.
\newblock {ARIADNE version 4: A Program for simulation of QCD cascades
  implementing the color dipole model}.
\newblock {\em Comput. Phys. Commun.}, 71:15--31, 1992,
  doi:10.1016/0010-4655(92)90068-A.

\bibitem{Bassetto:1982ma}
A.~Bassetto, M.~Ciafaloni, G.~Marchesini, and Alfred~H. Mueller.
\newblock {Jet Multiplicity and Soft Gluon Factorization}.
\newblock {\em Nucl. Phys. B}, 207:189--204, 1982,
  doi:10.1016/0550-3213(82)90161-4.

\bibitem{Bassetto:1983mvz}
A.~Bassetto, M.~Ciafaloni, and G.~Marchesini.
\newblock {Jet Structure and Infrared Sensitive Quantities in Perturbative
  QCD}.
\newblock {\em Phys. Rept.}, 100:201--272, 1983,
  doi:10.1016/0370-1573(83)90083-2.

\bibitem{Petersen:1984tc}
A.~Petersen.
\newblock {RECENT RESULTS FROM JADE AT PETRA}.
\newblock In {\em {22nd International Conference on High-Energy Physics}},
  pages I.312--313, 1984.

\bibitem{UA2:1984tht}
P.~Bagnaia et~al.
\newblock {Measurement of Jet Fragmentation Properties at the {CERN} $\bar{p}
  p$ Collider}.
\newblock {\em Phys. Lett. B}, 144:291--296, 1984,
  doi:10.1016/0370-2693(84)91823-9.

\bibitem{Marchesini:1987cf}
G.~Marchesini and B.R. Webber.
\newblock {Monte Carlo Simulation of General Hard Processes with Coherent QCD
  Radiation}.
\newblock {\em Nucl. Phys. B}, 310:461--526, 1988,
  doi:10.1016/0550-3213(88)90089-2.

\bibitem{Marchesini:1989yk}
G.~Marchesini and B.R. Webber.
\newblock {Simulation of {QCD} Coherence in Heavy Quark Production and Decay}.
\newblock {\em Nucl. Phys. B}, 330:261--283, 1990,
  doi:10.1016/0550-3213(90)90310-A.

\bibitem{Catani:1990rr}
S.~Catani, B.R. Webber, and G.~Marchesini.
\newblock {QCD coherent branching and semiinclusive processes at large x}.
\newblock {\em Nucl. Phys. B}, 349:635--654, 1991,
  doi:10.1016/0550-3213(91)90390-J.

\bibitem{Marchesini:1991ch}
G.~Marchesini, B.R. Webber, G.~Abbiendi, I.G. Knowles, M.H. Seymour, and
  L.~Stanco.
\newblock {HERWIG: A Monte Carlo event generator for simulating hadron emission
  reactions with interfering gluons. Version 5.1 - April 1991}.
\newblock {\em Comput. Phys. Commun.}, 67:465--508, 1992,
  doi:10.1016/0010-4655(92)90055-4.

\bibitem{Corcella:2000bw}
G.~Corcella, I.G. Knowles, G.~Marchesini, S.~Moretti, K.~Odagiri,
  P.~Richardson, M.H. Seymour, and B.R. Webber.
\newblock {HERWIG 6: An Event generator for hadron emission reactions with
  interfering gluons (including supersymmetric processes)}.
\newblock {\em JHEP}, 01:010, 2001, doi:10.1088/1126-6708/2001/01/010.

\bibitem{Gieseke:2003hm}
Stefan Gieseke, Alberto Ribon, Michael~H Seymour, P.~Stephens, and Bryan
  Webber.
\newblock {Herwig++ 1.0: An Event generator for e+ e- annihilation}.
\newblock {\em JHEP}, 02:005, 2004, doi:10.1088/1126-6708/2004/02/005.

\bibitem{Bellm:2015jjp}
Johannes Bellm et~al.
\newblock {Herwig 7.0/Herwig++ 3.0 release note}.
\newblock {\em Eur. Phys. J. C}, 76(4):196, 2016,
  doi:10.1140/epjc/s10052-016-4018-8.

\bibitem{Krauss:1999fc}
F.~Krauss, R.~Kuhn, and G.~Soff.
\newblock {APACIC++, a parton cascade in C++}.
\newblock {\em Acta Phys. Polon. B}, 30:3875--3894, 1999.

\bibitem{Kuhn:2000dk}
R.~Kuhn, F.~Krauss, B.~Ivanyi, and G.~Soff.
\newblock {APACIC++: A PArton Cascade In C++, version 1.0}.
\newblock {\em Comput. Phys. Commun.}, 134:223--266, 2001,
  doi:10.1016/S0010-4655(00)00201-0.

\bibitem{Gleisberg:2003xi}
Tanju Gleisberg, Stefan Hoeche, Frank Krauss, Andreas Schalicke, Steffen
  Schumann, and Jan-Christopher Winter.
\newblock {SHERPA 1. alpha: A Proof of concept version}.
\newblock {\em JHEP}, 02:056, 2004, doi:10.1088/1126-6708/2004/02/056.

\bibitem{Gleisberg:2008ta}
T.~Gleisberg, Stefan. Hoeche, F.~Krauss, M.~Schonherr, S.~Schumann, F.~Siegert,
  and J.~Winter.
\newblock {Event generation with SHERPA 1.1}.
\newblock {\em JHEP}, 02:007, 2009, doi:10.1088/1126-6708/2009/02/007.

\bibitem{ALEPH:2003obs}
A.~Heister et~al.
\newblock {Studies of QCD at $e^+ e^-$ centre-of-mass energies between 91-GeV
  and 209-GeV}.
\newblock {\em Eur. Phys. J. C}, 35:457--486, 2004,
  doi:10.1140/epjc/s2004-01891-4.

\bibitem{Buckley:2011ms}
Andy Buckley et~al.
\newblock {General-purpose event generators for LHC physics}.
\newblock {\em Phys. Rept.}, 504:145--233, 2011,
  doi:10.1016/j.physrep.2011.03.005.

\end{thebibliography}
\end{document}